\documentclass[sigconf,10pt]{acmart}
\usepackage{tikz}
\usepackage{glossaries}
\usepackage{tabularx}
\usepackage{float}
\usetikzlibrary{arrows.meta,positioning,fit,calc,decorations.pathreplacing}
\newacronym{ble}{BLE}{Bluetooth Low Energy}
\newacronym{pdoa}{PDoA}{Phase Difference of Arrival}
\newacronym{cs}{CS}{Channel Sounding}
\newacronym{big}{BIG}{Broadcast Isochronous Group}
\newacronym{bises}{BISes}{Broadcast Isochronous Streams}
\newacronym{bis}{BIS}{Broadcast Isochronous Stream}
\newacronym{cis}{CIS}{Connected Isochronous Stream}
\newacronym{vbig}{vBIG}{Virtual Broadcast Isochronous Group}
\newacronym{iot}{IoT}{Internet of Things}
\newacronym{rssi}{RSSI}{Received Signal Strength Indicator}
\newacronym{uwb}{UWB}{Ultra-wideband}
\newacronym{pulse}{PULSE}{Phase-based Unified Localization, Streaming and Emergency}
\newacronym{pct}{PCT}{Phase Correction Term}
\newacronym{tdoa}{TDoA}{Time Difference of Arrival}
\newacronym{pll}{PLL}{Phase-Locked Loop}
\newacronym{pbr}{PBR}{Phase-Based Ranging}
\newacronym{rtt}{RTT}{Round-Trip Time}
\newacronym{oob}{OOB}{Out-Of-Band}
\newacronym{pawr}{PAwR}{Periodic Advertising with Responses}
\newacronym{ptp}{PTP}{Precision Time Protocol}
\newacronym{lo}{LO}{Local Oscillator}
\newacronym{sdr}{SDR}{Software-Defined Radio}
\newacronym{df}{DF}{Direction Finding}
\newacronym{a2dp}{A2DP}{Advanced Audio Distribution Profile}
\newacronym{tws}{TWS}{True wireless stereo}
\newacronym{sig}{SIG}{Special Interest Group}
\newacronym{le}{LE}{Low Energy}
\newacronym{lc3}{LC3}{Low Complexity Communication Codec} 
\newacronym{isoc}{ISOC}{Isochronous Physical Channel}
\newacronym{pa}{PA}{periodic advertisement}
\newacronym{pdu}{PDU}{Protocol Data Unit}
\newacronym{base}{BASE}{Broadcast Audio Source Endpoint}
\newacronym{past}{PAST}{Periodic Advertising Synchronization Transfer}
\newacronym{saa}{SAA}{Seed Access Address}
\newacronym{nse}{NSE}{Number of Subevents}
\newacronym{bn}{BN}{Burst Number}
\newacronym{crc}{CRC}{Cyclic Redundancy Check}
\newacronym{acad}{ACAD}{Additional Controller Advertising Data}
\newacronym{csa}{CSA}{Channel Selection Algorithm}
\newacronym{sdu}{SDU}{Service Data Unit}
\newacronym{rds}{RDS}{Radio Data System}
\newacronym{dab}{DAB}{Digital Audio Broadcasting}
\newacronym{giv}{GIV}{Group Initialization Vector}
\newacronym{gskd}{GSKD}{Group Session Key Diversifier}
\newacronym{per}{PER}{Packet Error Rate}
\newacronym{pesq}{PESQ}{Perceptual Evaluation of Speech Quality}
\newacronym{stoi}{STOI}{Short-Time Objective Intelligibility}
\newacronym{plc}{PLC}{Packet Loss Concealment}
\newacronym{rtn}{RTN}{Retransmission Number}
\newacronym{cstf}{CSTF}{Control Subevent Transmission Flag}
\newacronym{cssn}{CSSN}{Control Subevent Sequence Number}
\usepackage{xspace}
\newcommand{\papername}{B-LEgato\xspace}
\AtBeginDocument{%
  }

\setcopyright{none}
\copyrightyear{2027}
\acmDOI{XXXXXXX.XXXXXXX}
\acmConference[MobiSys '27]{The 25th Annual International Conference on Mobile Systems, Applications and Services}{June 21--25, 2027}{Ho Chi Minh City, Vietnam}
\acmYear{2027}
\acmDOI{}
\acmISBN{}

\begin{document}

%%
%% The "title" command has an optional parameter,
%% allowing the author to define a "short title" to be used in page headers.
\title{B-LEgato: Seamless Handover for Wide-Area Auracast}

%%
%% The "author" command and its associated commands are used to define
%% the authors and their affiliations.
%% Of note is the shared affiliation of the first two authors, and the
%% "authornote" and "authornotemark" commands
%% used to denote shared contribution to the research.
\author{Adelina Giurea}
\email{adelina.giurea@ugent.be}
\orcid{0009-0006-3183-8000}
\affiliation{%
  \institution{IDLab, Ghent University - imec}
  \city{Ghent}
  \country{Belgium}}

\author{Jorg Wieme}
\email{jorg.wieme@ugent.be}
\orcid{0000-0003-4542-0490}
\affiliation{%
  \institution{IDLab, Ghent University - imec}
  \city{Ghent}
  \country{Belgium}}

\author{Eli De Poorter}
\email{eli.depoorter@ugent.be}
\orcid{0000-0002-0214-5751}
\affiliation{%
  \institution{IDLab, Ghent University - imec}
  \city{Ghent}
  \country{Belgium}}

\author{Jeroen Hoebeke}
\orcid{0000-0003-2039-007X}
\email{jeroen.hoebeke@ugent.be}
\affiliation{%
  \institution{IDLab, Ghent University - imec}
  \city{Ghent}
  \country{Belgium}}

\begin{abstract}
Auracast brings connectionless, one-to-many audio to \gls{ble} and enables public announcements and assistive listening in large venues such as airports, stations, and theaters. However, a single broadcaster cannot cover a large venue, and a listener who moves between broadcasters has to rejoin the broadcast, interrupting the audio. Furthermore, a listener cannot play personal audio and still be certain to receive an announcement from its start. This paper presents \papername, a wide-area Auracast system that synchronizes neighboring broadcasters carrying the same audio while assigning them different access addresses. This allows a receiver to switch broadcasters by changing radio parameters without requiring resynchronization to the broadcast. \papername signals an upcoming announcement through periodic advertising, allowing a receiver to join the broadcast in time for the first audio frame. We implemented \papername on commodity hardware and deployed four broadcasters in an industrial environment. Our system reduces the median handover inter-frame gap from 1.0 s for the rescan baseline to 10 ms, and reduces frame loss around handovers from 16.0\% for the stock receiver to 7.2\% with an increase in receiver current consumption of up to 17\%. With a 250~ms lead time, receivers join announcements before their first frame, while drawing 81\% less current when idle. Standard receivers, including a commercial device, receive \papername broadcasts without modification.
\end{abstract}

\begin{CCSXML}
<ccs2012>
   <concept>
       <concept_id>10003033.10003039.10003044</concept_id>
       <concept_desc>Networks~Link-layer protocols</concept_desc>
       <concept_significance>300</concept_significance>
       </concept>
   <concept>
       <concept_id>10003033.10003106.10003113</concept_id>
       <concept_desc>Networks~Mobile networks</concept_desc>
       <concept_significance>500</concept_significance>
       </concept>
   <concept>
       <concept_id>10010520.10010553.10010562</concept_id>
       <concept_desc>Computer systems organization~Embedded systems</concept_desc>
       <concept_significance>300</concept_significance>
       </concept>
   <concept>
       <concept_id>10003120.10011738</concept_id>
       <concept_desc>Human-centered computing~Accessibility</concept_desc>
       <concept_significance>100</concept_significance>
       </concept>
 </ccs2012>
\end{CCSXML}

\ccsdesc[300]{Networks~Link-layer protocols}
\ccsdesc[500]{Networks~Mobile networks}
\ccsdesc[300]{Computer systems organization~Embedded systems}
\ccsdesc[100]{Human-centered computing~Accessibility}

\keywords{Bluetooth Low Energy, LE Audio, Auracast, broadcast audio, seamless handover, time synchronization, public announcements, assistive listening}

\setcopyright{none}
\settopmatter{printacmref=true}

\maketitle
\glsresetall

\section{Introduction}

Current public announcement systems in airports, train stations, and university campuses typically deliver safety, travel, and operational information through a shared acoustic channel carrying a single audio stream, so multilingual messages must be repeated sequentially. Announcements are also often hard to understand over ambient noise, particularly for the more than 5\% of the global population with disabling hearing loss~\cite{WHO}. To improve accessibility, many public venues also rely on traditional assistive listening systems, such as induction loops. However, these systems support only a single audio channel, require dedicated infrastructure, and serve only telecoil-equipped hearing aids or dedicated headset receivers.

Bluetooth has dominated wireless audio streaming for decades, traditionally relying on one-to-one connection-\linebreak oriented communication~\cite{a2dp}. To overcome this limitation, the Bluetooth \gls{sig} introduced \gls{le} Audio, enabling power-efficient unicast and broadcast audio streaming over \gls{ble} through isochronous channels~\cite{bluetoothCore52}. Building on these capabilities, Auracast provides a standardized framework for discovering and receiving audio broadcasts. Its connectionless, one-to-many distribution model allows an unlimited number of receivers to join without individual connections, while multiple synchronized audio streams can support applications such as simultaneous multilingual announcements.

Auracast is now entering public spaces, with gate announcements at Frankfurt Airport~\cite{frankfurt} and a permanent installation at the Sydney Opera House~\cite{sydney}. However, large venues require multiple broadcasters. As listeners move between coverage areas, signal and audio quality degrade, and current receivers require users to switch broadcasters manually, interrupting playback. Furthermore, listeners usually prefer their own audio and need the broadcast only during an announcement. The standard indicates only whether a broadcast currently carries audio~\cite{pbp}, giving receivers no advance notice of an announcement. This forces users either to listen to a mostly silent stream or risk missing announcements.

Addressing these limitations is challenging because Auracast is a unidirectional broadcast system. Unlike cellular and Wi-Fi networks, where the infrastructure assists handovers~\cite{8812724, 10634004}, an Auracast broadcaster is unaware of its receivers, so each receiver must decide independently when to switch and to which broadcaster. As neighboring broadcasters typically operate with independent timing, a naive transition interrupts audio playback. Finally, a receiver playing personal audio must also allocate radio resources to monitor the broadcast for upcoming announcements.

This paper presents \papername, a seamless wide-area Auracast system where time-synchronized broadcasters allow a receiver to switch broadcasters with an interruption of only one isochronous interval. We make the following contributions:

\begin{itemize}
    \item We introduce a new control \gls{pdu} that distributes neighboring broadcasters' parameters through synchronized control subevents, enabling receivers to discover and access neighboring broadcasts without additional scanning.
    \item We develop a collision-aware sampling mechanism that allows single-radio receivers to measure neighboring broadcasters' \gls{rssi} without interrupting audio reception, enabling receiver-driven handover decisions.
    \item We show that \papername extends to receivers supported by a Broadcast Assistant, which observes the advertising channels and triggers the handover based on signal quality feedback from the receiver.
    \item We extend the \gls{pa} with advance announcement signaling, allowing receivers to play personal audio while joining public broadcasts before the first announcement frame.
    \item We evaluate \papername in a physical deployment with multiple broadcasters, quantifying packet loss, switching interruption, and power consumption compared to a receiver following the Auracast standard.
\end{itemize}

\section{Background on Auracast} \label{sec:background}

\subsection{Discovery and Synchronization}
\label{subsec:discovery_and_sync}
\begin{figure*}
    \centering
    \includegraphics[width=1\linewidth]{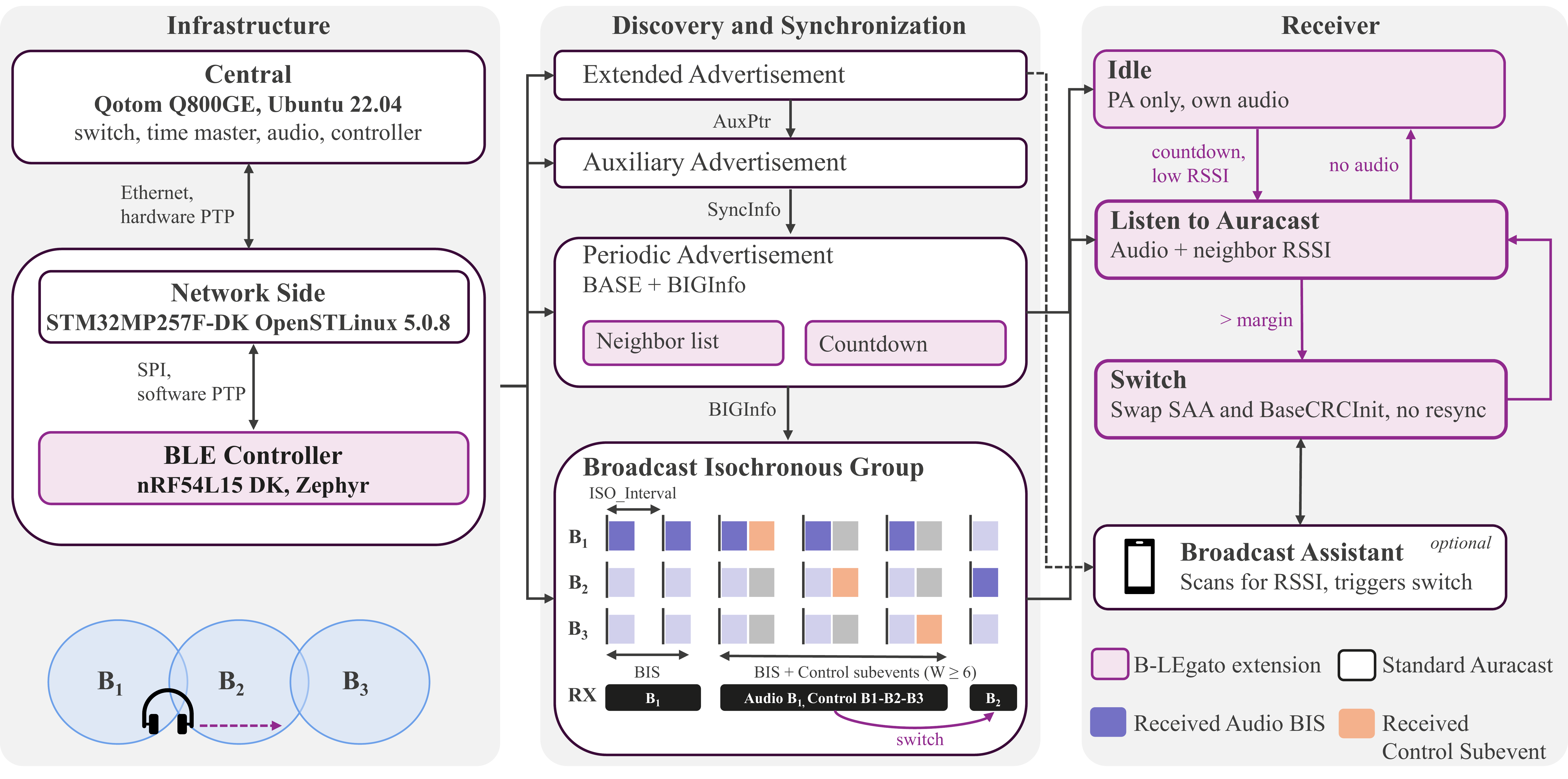}
    \caption{B-LEgato architecture. Time-synchronized broadcasters add a neighbor list and an announcement countdown to the standard Auracast discovery chain. A receiver samples its neighbors' simultaneous control subevents and switches seamlessly between broadcasters.}
    \Description{Three-panel diagram of the B-LEgato system with a legend at the bottom: pink boxes are B-LEgato extensions, white boxes are standard Auracast, purple squares are received audio BIS packets, and orange squares are received control subevents.
    Left panel, Infrastructure: a central mini PC (Qotom Q800GE, Ubuntu 22.04) acts as switch, time master, audio source and controller. It connects over Ethernet with hardware PTP to the network side of each broadcaster, an STM32MP257F-DK running OpenSTLinux. That board connects over SPI with software PTP to a BLE controller, an nRF54L15 DK running Zephyr. Below this, three overlapping circular coverage areas B1, B2 and B3 show a listener with headphones moving from B1 towards B2.
    Middle panel, Discovery and Synchronization: a vertical chain shows the extended advertisement pointing through AuxPtr to the auxiliary advertisement, which points through SyncInfo to the periodic advertisement. The periodic advertisement carries the BASE and BIGInfo, plus two B-LEgato additions: a neighbor list and an announcement countdown. Through BIGInfo it leads to the Broadcast Isochronous Group. There, three rows B1, B2 and B3 show time-aligned BIG events of one ISO interval each, with BIS subevents followed by control subevents repeated over at least six events. A receive row underneath shows the receiver taking audio from B1, then the control subevents of B1, B2 and B3 in consecutive events, and then switching to receive audio from B2.
    Right panel, Receiver: a state diagram. In Idle, the receiver follows only the periodic advertising and plays its own audio. A countdown or low RSSI moves it to Listen to Auracast, where it receives audio and measures neighbor RSSI. If no audio is playing, it returns to Idle. When a neighbor exceeds the handover margin, the receiver goes to Switch, where it swaps the SAA without resynchronizing, and then returns to listening. An optional Broadcast Assistant, a smartphone, scans for RSSI and triggers the switch.}
    \label{fig:architecture}
\end{figure*}

Figure \ref{fig:architecture} illustrates the system architecture. The central part shows the discovery of a broadcast and subsequent synchronization to its associated \gls{big}. The receiver scans the three primary \gls{ble} advertising channels, where a primary-channel advertising packet uses the AuxPtr field to indicate the timing and channel of a subsequent auxiliary advertising packet~\cite{hunn2024}. The auxiliary advertising packet carries broadcast identification information and a SyncInfo field containing the parameters required to synchronize with the corresponding \gls{pa} train. The \gls{pa} train is a periodic stream of packets describing the broadcaster. It carries the \gls{base} and \texttt{BIGInfo} fields, which provide the codec, stream mapping, timing, and configuration parameters required to receive the broadcast (Appendix~\ref{app:biginfo}).

\subsection{Broadcast Isochronous Groups}
\begin{figure}
    \centering
    \includegraphics[width=\columnwidth]{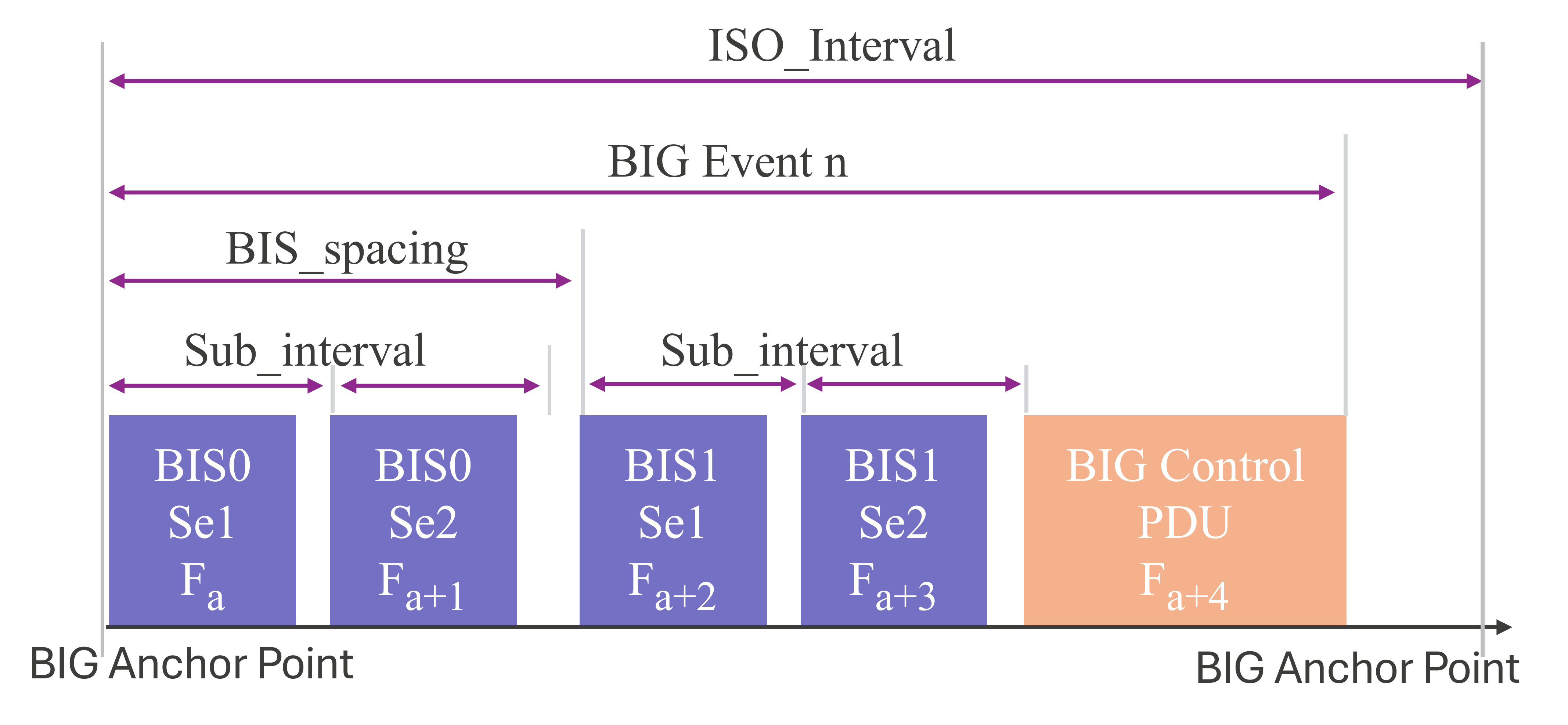}
    \caption{Timing of a \gls{big} event with two \glspl{bis}, showing subevent spacing, frequency-channel changes, and a control \gls{pdu}.}
    \Description{Timing diagram of one \gls{big} event between consecutive \gls{big} anchor points. The event contains two \glspl{bis}, each with two subevents. Sub_Interval marks the spacing between subevents within a \gls{bis}, and BIS_Spacing marks the spacing between the \gls{bis} events. The labels F sub a through F sub a plus three identify the frequency channels used by the four \gls{bis} subevents. An optional \gls{big} control \gls{pdu} follows the \gls{bis} transmissions at the \gls{big} Control Offset, on the frequency labeled F sub a plus four.}
    \label{fig:big}
\end{figure}

The timing structure of a \gls{big} event is illustrated in Figure~\ref{fig:big}. A \gls{big} contains one or more \acrfullpl{bis}, each carrying an audio stream (e.g. announcements in different languages or the left and right audio channels of a stereo stream). All \glspl{bis} in a \gls{big} share a common timing structure defined by the \texttt{BIGInfo}. A \gls{big} event occurs every \texttt{ISO\_Interval}. Each \gls{bis} consists of \gls{nse} subevents separated by \texttt{Sub\_Interval}, while \texttt{BIS\_Spacing} determines whether streams are transmitted sequentially or interleaved. The \gls{bn} parameter specifies the number of new payloads transmitted per interval and the remaining subevents are used for retransmissions or pre-transmissions, since the receiver cannot provide feedback on lost packets. Each subevent is transmitted on a different data channel selected by the \gls{csa} from the \gls{saa} and channel map provided in the \texttt{BIGInfo}~\cite{bluetoothCore52}.

\subsection{Control Subevent}
\label{subsec:control_subevent}
Because a \gls{big} is connectionless, the broadcaster needs a way to notify synchronized receivers of changes. When needed, it adds a control subevent after the final subevent of the last \gls{bis}, as shown in Figure~\ref{fig:big}~\cite{bluetoothCore52}. This extends the \gls{big} event without moving the audio subevents or anchor points, and the control subevent is not counted in the \gls{nse}. It uses a separate access address derived from the \gls{saa} and is sent on a different data channel. The specification defines two control messages: a channel-map update and a \gls{big} termination indication, and reserves the remaining opcodes for future use. The \gls{cstf} in the \gls{bis} \gls{pdu} header signals the presence of a control subevent, while the \gls{cssn} lets receivers identify new control content. Each control message is repeated in at least six consecutive \gls{big} events, and only one message can be active at a time.

\subsection{Power-Saving Options}
\label{subsec:power_saving_options}
Once synchronized to the \glspl{bis}, a receiver no longer needs the \gls{pa} train, as the control subevent announces changes to the \gls{big}. The receiver can then sleep for the rest of a \gls{big} event once it has received a packet and save power. Furthermore, a Broadcast Assistant, such as a smartphone, can scan on behalf of small devices such as earbuds and transfer the \gls{pa} synchronization over a connection using \gls{past}. Finally, a broadcaster can indicate in its metadata if a stream currently carries audio~\cite{pbp}, allowing a receiver to skip a silent broadcast.

\section{\papername Design} \label{sec:design}
\papername has three goals: (i) seamless broadcaster switching, (ii) discovery and synchronization to neighboring broadcasters without scanning or sending an uplink packet, and (iii) announcement reception while playing personal audio. Figure~\ref{fig:architecture} illustrates the \papername architecture and reception schedule. Multiple broadcasters with overlapping coverage transmit the same audio streams, each in its own \gls{big}, with all \glspl{big} time-aligned. Each broadcaster advertises its neighbors’ parameters, enabling discovery without scanning the primary channels. In each \gls{big} event, all broadcasters transmit a control subevent simultaneously, letting a receiver sample one broadcaster per event.

\subsection{Switching Requirements}
\label{sec:switching}
In standard Auracast deployments, independent broadcasters operate without coordinated timing. Consequently, switching requires repeating the discovery and synchronization procedure (Section~\ref{subsec:discovery_and_sync}), interrupting playback. Two alternatives could avoid this procedure. First, all broadcasters could transmit identical packets on the same channel, so the receiver never switches. However, concurrent \gls{ble} transmissions require alignment within 250~ns, which commodity controllers cannot guarantee~\cite{10.1145/3462755}. Even when aligned, carrier frequency offsets cause beating, which corrupts packets when a receiver is between two broadcasters of similar signal strength. Second, the broadcasters could transmit their copies one after another within each \texttt{ISO\_Interval}, but each additional broadcaster consumes airtime otherwise available for additional \glspl{bis} and retransmissions.

\papername instead aligns the broadcasters in time and separates them in frequency. All broadcasters use identical \gls{pa} and \gls{big} parameters except for their access addresses and \gls{crc} initialization values, giving each broadcaster its own hopping sequence. Broadcasters schedule their events relative to a common time reference and transmit each audio frame in the same \gls{big} event, preserving the event counter, anchor timing, and audio sequence across switches. A switch therefore only replaces the access address and \gls{crc} initialization value, without new synchronization, gaps, or repeated frames. Standard receivers remain unaffected because they follow a single broadcaster.

Unlike concurrent transmissions, \papername does not require sub-microsecond alignment. Within a \gls{big} event, a receiver times each subevent relative to the anchor point of its current broadcaster. The specification requires a minimum subevent space $T_\mathrm{MSS}$ of 150~\textmu s between consecutive subevents~\cite{bluetoothCore52}. Sampling another broadcaster therefore requires
\begin{equation}
    \epsilon + T_\mathrm{tune} < T_\mathrm{MSS},
    \label{eq:timing}
\end{equation}
where $\epsilon$ is the timing offset between two broadcasters and $T_\mathrm{tune}$ the time needed to change channel and access address. As $T_\mathrm{tune}$ is a few tens of microseconds on current radios, any method keeping $\epsilon$ well below 100~\textmu s suffices. Section~\ref{sec:implementation} describes our synchronization method.

\subsection{Learning Neighbors Without Scanning}
A receiver that only knows its current broadcaster has to discover the others. In a standard deployment, it scans the primary advertising channels for broadcasters with the same broadcast name~\cite{sigguide} and synchronizes to the \gls{pa} train of each candidate to read its \texttt{BIGInfo}. Scanning occupies the radio and is power hungry for earbuds and hearing aids. A Broadcast Assistant moves this cost to a smartphone, yet excludes receivers without one. Since the venue’s broadcasters are known to the infrastructure, each \papername broadcaster advertises its neighbors’ parameters in two lists.

\textbf{Neighbor-aware periodic advertisement.} Each broadcaster advertises its neighbors’ \gls{pa} access addresses and \texttt{CRCInit} values in an additional advertising data structure that standard receivers ignore. Since all other \gls{pa} parameters are shared, these seven octets per neighbor suffice to follow its \gls{pa} train. Joining one broadcaster therefore reveals the listed handover candidates. The list is placed in the advertising data rather than \gls{acad}, which is intended for information about the advertising train and its \gls{big}. Moreover, the \texttt{BIGInfo} already occupies 35 of the extended header's 63 octets~\cite{bluetoothCore52}. A single \texttt{AUX\_SYNC\_IND} lists up to 26 neighbor entries alongside a typical \gls{base}. Larger deployments can chain \glspl{pdu} or list only direct neighbors.

\textbf{Shared BIG information.} Receiving a neighbor's \gls{big} additionally requires its \gls{saa} and \texttt{BaseCRCInit}. Obtaining these from each neighbor's \texttt{BIGInfo} requires a separate \gls{pa} reception per neighbor. This incurs delays because the \gls{pa} interval is typically much longer than the \texttt{ISO\_Interval} and requires following the neighbors’ \gls{pa} trains. \papername instead distributes these parameters within the \gls{big} through a new control \gls{pdu} with an opcode reserved for future use, which standard receivers ignore~\cite{bluetoothCore52}. The \gls{pdu} contains a six-octet entry per neighbor and a two-octet instant, explained in Section~\ref{sec:design-measure}. Although the entries rarely change, distributing them within the \gls{big} lets receivers obtain updates without following \gls{pa} trains, for example when a broadcaster is moved or added. The control \gls{pdu} is not constrained by the \texttt{Max\_PDU} advertised in \texttt{BIGInfo} and lists up to 41 broadcasters within its 251-octet payload.

\subsection{Measuring Neighbors Without Losing Audio} \label{sec:design-measure}

A single-radio receiver cannot listen to its current broadcaster and a neighbor simultaneously. As all broadcasters are time-aligned, three moments are available for a measurement. The first is the \gls{pa} train of a neighbor. However, a \gls{pa} event offers only one measurement per \gls{pa} interval, and the receiver misses the \gls{pa} packet of its own broadcaster, including the announcement element described in Section~\ref{sec:design-announcement}. The second is the \gls{bis} subevent of a neighbor after the receiver has received its audio frame from the current broadcaster. The drawback is that a receiver at the edge of a coverage area, which is where handover is needed, depends on its retransmissions, so each slot spent measuring is a slot that cannot be used for retransmissions. The third is the control subevent, which is sent after all \gls{bis} subevents and carries no audio.

\papername measures neighbors during the control subevent. All broadcasters transmit their control \gls{pdu} in the same \gls{big} events, each on a channel derived from its own \gls{saa}. After receiving its broadcaster’s control \gls{pdu}, a receiver uses subsequent copies to sample neighboring broadcasters’ \gls{rssi} without decoding their messages or missing audio, as Figure~\ref{fig:architecture} shows. 

\textbf{Measurement window.} We call the consecutive \gls{big} events that carry the same control message a measurement window. Each control message is repeated over $W$ \gls{big} events, with $W \geq 6$~\cite{bluetoothCore52}, so a window lasts $W$ \gls{big} events and allows up to $W-1$ neighbor measurements. Broadcasters start a new window every $T_m$, without receiver requests. The instant field in the control \gls{pdu} marks the end of the window, so a receiver that misses the first copies still knows when the window ends and follows the same schedule.
Transmitting the control message in every event would minimize the waiting time for the next window, but extends every \gls{big} event and keeps both broadcasters and receivers active. On the 2M~PHY, the control \gls{pdu} occupies $T_\mathrm{ctrl} = (60 + 24N)$~\textmu s for $N$ listed neighbors, which must fit within the \texttt{ISO\_Interval} next to all \gls{bis} subevents. The period $T_m$ trades the cost of these receptions against the responsiveness in fast-changing environments. Each broadcaster should list only its nearest neighbors to limit both airtime and the number of measurements required.

\textbf{Collision-aware sampling.} As all control subevents occur at the same time, two broadcasters that select the same channel in an event collide at the receiver, corrupting the measurement. With $N+1$ broadcasters selecting uniformly among the 37 data channels, a neighbor shares its channel with at least one other broadcaster with probability
\begin{equation}
    p_\mathrm{col} = 1 - \left(\tfrac{36}{37}\right)^{N},
    \label{eq:collision}
\end{equation}
which amounts to 8\% for three neighbors and 22\% for nine. The receiver predicts which channels overlap from the broadcasters' \glspl{saa} and event counter, and switches only to those transmitted on a non-overlapping channel. Among these candidates, it selects the one with the fewest measurements.

\subsection{Announcement-Aware Listening} \label{sec:design-announcement}
Receiving a \gls{big} in every \texttt{ISO\_Interval} competes for the radio with personal audio. The audio active state of the Public Broadcast Profile (Section~\ref{subsec:power_saving_options}) allows a receiver following the \gls{pa} train to skip a silent broadcast. However, the state carries no timing, so a receiver reacting to it joins the \gls{big} after the announcement has started.

\papername extends this state with a notification element in the \gls{acad} of each broadcaster, counting down the \gls{big} events until the audio starts. As the \gls{acad} accompanies every \texttt{AUX\_SYNC\_IND}, a receiver following the \gls{pa} train observes this element without additional overhead. Between announcements, the \gls{big} remains active without carrying audio. Receivers follow only the \gls{pa} train, leaving the radio available for personal audio. On receiving the notification, a receiver uses the advertised \texttt{BIGInfo} to synchronize before the first audio frame and returns to \gls{pa}-only reception after the announcement. With lead time $T_{lead}$ and \gls{pa} interval $T_{PA}$, the element is advertised at least $\lfloor T_{lead}/T_{PA}\rfloor$ times before audio starts. It remains present during the announcement, allowing receivers that miss all advance copies of the notification to join after their next successful \gls{pa} reception, although they miss the beginning.

\subsection{Receiver-Driven Handover} \label{sec:design-receiver}

\begin{figure}
    \centering
    \includegraphics[width=1\linewidth]{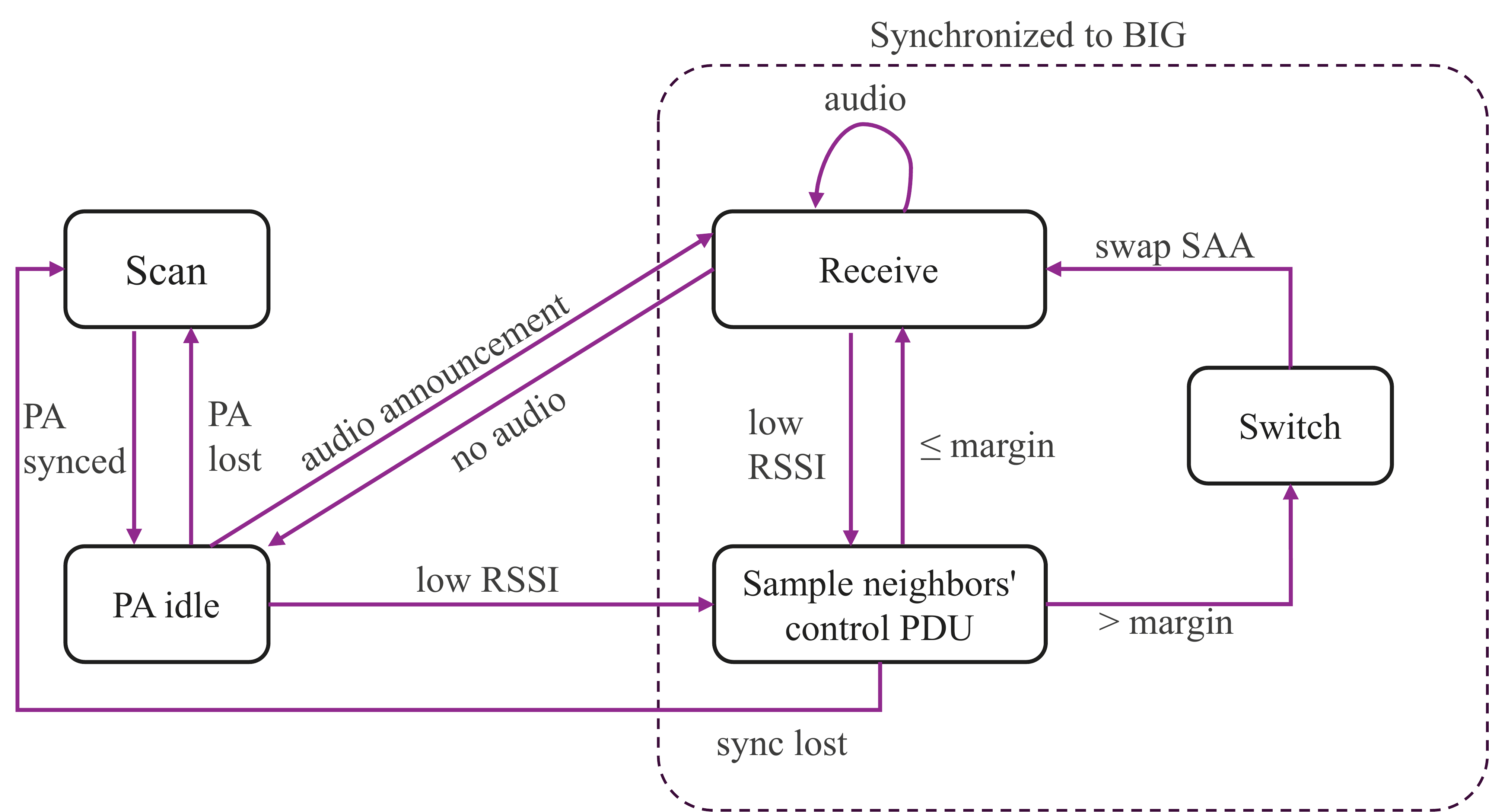}
    \caption{Receiver-driven handover state machine. Low \gls{rssi} or an announcement moves the receiver from the \gls{pa} train to the \gls{big}, where it samples its neighbors and switches when one exceeds the handover margin. The dashed boundary marks the \gls{big}-synchronized states.}
    \Description{State diagram with five states: Scan, PA idle, Receive, Sample neighbors' control PDU, and Switch. Scan transitions to PA idle when PA is synced. PA idle returns to Scan when PA is lost. From PA idle, an audio announcement leads to Receive, while low RSSI leads to neighbor sampling. A dashed boundary around Receive, Sample neighbors' control PDU, and Switch marks synchronization to the BIG. Receive loops on audio, moves to sampling on low RSSI, and returns to PA idle when there is no audio. Sampling returns to Receive when the neighbor's RSSI is at or below the handover margin. It leads to Switch when the RSSI is above the margin. Switch returns to Receive after the SAA is swapped.}
    \label{fig:receiver-state}
\end{figure}

A \papername receiver follows both the \gls{pa} train and the \gls{big} of its current broadcaster, moving between them as shown in Figure~\ref{fig:receiver-state}. As neighbors are measured in the control subevents of the \gls{big}, the receiver takes every handover decision while synchronized to the \gls{big}.

\textbf{Handover metric.} \papername compares broadcasters by their \gls{rssi}. The receiver measures a neighbor's \gls{rssi} during the control subevent. Since all broadcasters send their control subevent at the same time and repeat it over $W \geq 6$~\cite{bluetoothCore52} consecutive \gls{big} events, the receiver gets $W-1$ chances per window to listen to neighbors. With 3 neighbors and $W > 6$, it can sample each neighbor twice per window. Only \glspl{pdu} with a valid \gls{crc} are used, and the measurements are averaged over time to smooth out fast fading.

\textbf{Handover decision.} At the end of the window, the receiver selects the broadcaster with the highest average \gls{rssi}. It switches only if that broadcaster's average \gls{rssi} exceeds the current broadcaster's by more than the handover margin. This margin helps prevent oscillation between broadcasters with similar signal strengths. The control \gls{pdu} carries the switch instant, expressed as a \gls{big}-event count. The receiver applies the switch at that instant, between the current and next \gls{big} events, as described in Section~\ref{sec:switching}. It then follows the selected broadcaster's \gls{pa} train using the corresponding access address and \texttt{CRCInit} from the neighbor list.

\textbf{Idle tracking.} A receiver that only follows the \gls{pa} train still moves through the venue, yet has no control subevents to measure. Following the \gls{big} continuously would defeat the purpose of the idle state. \papername therefore monitors the \gls{rssi} of the \gls{pa} train and synchronizes to the \gls{big} when its average falls below a threshold or when the announcement element signals upcoming audio. Once synchronized, the receiver runs a measurement window and switches if needed. When the \gls{big} carries no audio, the receiver returns to the \gls{pa} train after the handover decision, now following the selected broadcaster, and otherwise remains synchronized until the announcement ends.

\subsection{Assistant-Driven Handover}

Receivers such as earbuds and hearing aids have small batteries, and the additional receptions of the measurement windows reduce their battery life. A listener often carries a smartphone with a larger battery and a radio that can scan continuously. \papername therefore also supports an assistant-driven mode, where a Broadcast Assistant performs the measurements and takes the handover decision. The assistant measures the \gls{rssi} of each broadcaster following their advertisements on the primary channels or the \gls{pa} packets. As these measurements only approximate the signal at the assistant, the receiver (e.g. earbuds or hearing aids) periodically reports the audio and signal quality, such as lost audio frames and \gls{rssi}. Based on this, the assistant adapts its decision and the receiver switches at the next \gls{big} event with the mechanism of Section~\ref{sec:design-receiver}. The assistant could also follow the \gls{pa} train itself and forward the \texttt{BIGInfo} only when an announcement is signaled, removing all advertising reception from the receiver.

\section{Implementation}  \label{sec:implementation}
To show that \papername runs on commodity \gls{ble} hardware, and to evaluate it with multiple broadcasters, we implemented a prototype consisting of synchronized broadcasters, receivers, and an optional assistant (Figure~\ref{fig:architecture}). \papername requires no new radio hardware, but standard \gls{ble} stacks lack three capabilities it depends on: (i) a common time base across broadcasters, so that their \glspl{big} remain aligned well within the bound of Eq.~\eqref{eq:timing}, (ii) broadcaster support for the new control \gls{pdu}, the neighbor list, and the announcement countdown, and (iii) receiver support for sampling neighbors and switching broadcasters within a \gls{big} event. This section describes how we realized each of them. 

\subsection{Architecture}
Each broadcaster combines two devices (Figure~\ref{fig:architecture}, left). An STM32MP257F-DK handles the network side and time synchronization, and an nRF54L15 DK with an external dipole antenna runs the Zephyr Bluetooth host and controller. A central PC connects to all broadcasters over Ethernet, acts as time master, and issues every command with a target time in global time, which the broadcaster executes at that time. Most changes reside in the link-layer controller. It places the \gls{big} and \gls{pa} anchors on the shared time base, transmits the control \gls{pdu} and the \gls{acad} countdown, and on the receiver samples neighbors and swaps the \gls{saa} and \texttt{BaseCRCInit}. The host configures these functions through vendor-specific HCI commands.

The receiver is an nRF54L15 DK running the receiver-driven, assistant-driven, or standard firmware. The assistant is an Android application on a Google Pixel~10. Unless stated otherwise, we use a $T_{ISO}$ of 10~ms, a \gls{pa} interval of 60~ms, a measurement period $T_m$ of 10~s, and a handover margin of 3~dB. Appendix~\ref{app:params} shows a broadcaster and lists all parameters.

\subsection{Time Synchronization}
The central acts as \gls{ptp} grandmaster, synchronizing the STM32 boards over Ethernet with hardware timestamping. Each STM32 forwards this time to its nRF54L15 over SPI. Both devices timestamp the same falling edge of the chip-select line, the STM32 through a GPIO loopback ($T_1$) and the nRF54L15 in a GPIO interrupt ($T_2$), so the offset follows directly as $T_2 - T_1$, avoiding the software-timed and asymmetric return path of a delay request. A follow-up frame delivers $T_1$, flagged when the kernel timestamp is unreliable because it fell outside the duration of the chip-select write. Synchronization frames are sent between a \gls{big} event and the next \gls{pa} event, as interrupt latency after a \gls{big} event delays $T_2$ by up to 250~\textmu s. During audio transmission, audio frame headers serve as synchronization frames, with $T_1$ piggybacked on the next frame to reduce SPI traffic. The nRF54L15 estimates its offset and drift with a least-squares fit, rejecting outliers through a mean-shift on the residuals and restarting after a step of the master clock.

The controller places its first \gls{big} event at $\lceil (t_{start} + T_{setup}) \allowbreak / T_{ISO} \rceil\, T_{ISO}$ in global time, where $T_{setup}$ exceeds the setup time of the slowest broadcaster, with the \gls{pa} train offset by $T_{ISO}/2$ to avoid overlap. In every event, it shifts its next event by $\hat{d}\,T_{ISO} - e/8$, clamped to $\pm$8~\textmu s, with $\hat{d}$ the estimated drift and $e$ the error to the nearest grid point. The \gls{pa} train uses the same correction once per \gls{pa} event. The \gls{big} correction is paused during a measurement window, so that the neighbors remain at a fixed offset within the sampling window of the receiver. The accumulated correction is applied after the window, while the drift over $N \times T_{ISO}$~ms remains negligible.

\subsection{Broadcaster}
The host carries the neighbor list in the \gls{pa} as manufacturer-specific data. Every $T_m$, the central starts a measurement window through a timed HCI command. Since all controllers execute it at the same global time, their control subevents start on the same \gls{big} event counter, while $T_m$, the number of control subevents, and the neighbor list remain configurable at run time. Likewise, each audio frame derives its sequence number from its target time rather than its arrival, so all broadcasters transmit the same frame in the same \gls{big} event. An announcement command starts the countdown in the \gls{acad}.

\subsection{Receiver}
For each window, the receiver precomputes the channel of every neighbor's control subevent by applying \gls{csa}~\#2. The radio of the nRF54L15 is ready about 40~\textmu s after it is enabled on a new channel and switches off within 2~\textmu s~\cite{nrf54l15}, so Eq. ~\eqref{eq:timing} allows a timing offset between broadcasters of up to 108~\textmu s. The receiver opens its radio for a neighbor's control subevent within a sampling window of $\pm$20~\textmu s around the anchor of its own broadcaster. A switch is applied at the end of the event following the decision, so no radio setup sees partially updated parameters. As the radio cannot open before its scheduled slot, the receiver advances the next event and widens its receive window, after which drift compensation re-centers on the new broadcaster. The \gls{pa} train uses a larger margin, as it is corrected only once per \gls{pa} event, and the receiver discards \texttt{BIGInfo} from the previous broadcaster. In the assistant-driven mode, the receiver stores the neighbor list but runs no measurement window. On a loss of synchronization, our implementation resynchronizes from the \gls{pa} train or scans again.

\subsection{Assistant}
The assistant communicates with the receiver over a custom GATT service, through which the receiver reports its audio and signal quality periodically and after each state change. The assistant measures the broadcasters using their extended advertisements and instructs the receiver to switch when another broadcaster exceeds the current one by the handover margin in consecutive evaluations. If the receiver reports low \gls{rssi}, the assistant reduces the margin.

\section{\papername Performance Evaluation}  \label{sec:evaluation}

\subsection{Experimental Setup}\label{sec:deployment}

\begin{figure} 
    \centering
    \includegraphics[width=\columnwidth]{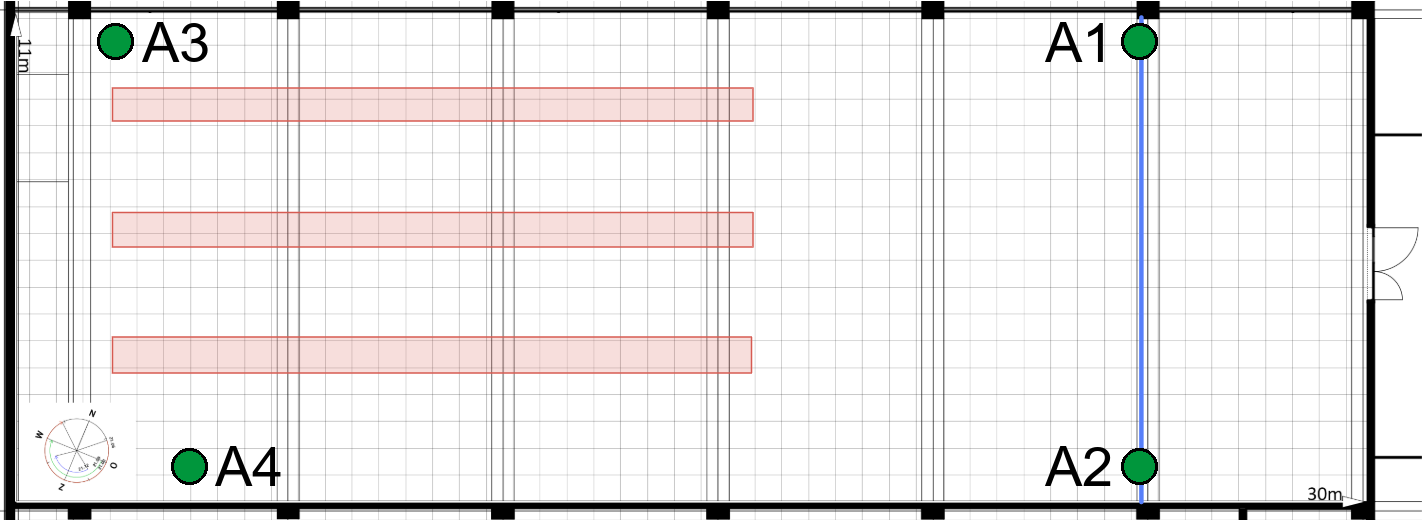} \\
    \includegraphics[width=\columnwidth]{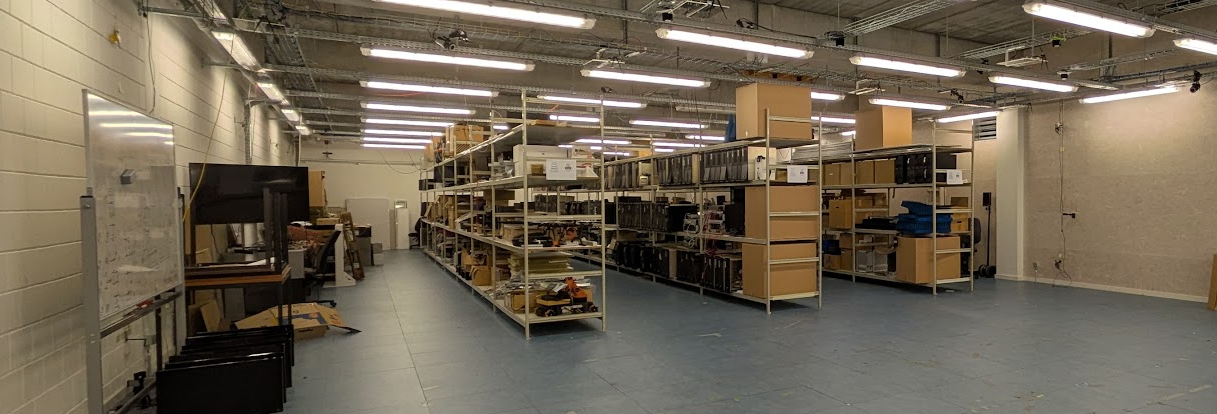}
    \caption{Deployment in the Industrial IoT lab. Top: floorplan with the four broadcasters. Bottom: the rack area, seen from below broadcaster A2.}
    \Description{Floorplan of a lab of about 23 by 11 meters, with a rack area and an open area, four broadcaster positions, and the walking loop. Below it, a photo of the rack area with metal racks holding boxes and equipment, and a broadcaster mounted on top of a rack.}

    \label{fig:floorplan}
\end{figure}

We deploy \papername in an Industrial IoT lab representing a warehouse~\cite{iiotlab}, combining its two areas into a single space, shown in Figure~\ref{fig:floorplan}. The first area of 17 by 11~m contains rows of metal racks, filled with cardboard boxes and electronic equipment, whereas the second area of 6 by 11~m is open floor, creating both line-of-sight and non-line-of-sight conditions. The four broadcasters are placed on top of the racks, with their antennas pointing downward beyond the edge of the rack to limit shadowing by the metal frame. During the experiments, a person carries the receiver about 40~cm in front of the body at a height of about 1~m, with the assistant nearby. The measurements were performed by two people across multiple days, in a lab with active Wi-Fi networks and possibly other Bluetooth devices.

\subsection{Evaluation Metrics}
\label{sec:eval:metrics}

All receivers are compared on the same audio, aligned on the \gls{big} event counter, so a given frame index refers to the same frame for every receiver. A frame is lost when no copy passes the \gls{crc} check, including events where the receiver is not synchronized to the \gls{big}. 

\textbf{Switching interruption} is the longest run of consecutive events without a delivered frame during a broadcaster change. An interruption of 10~ms equals one isochronous interval and corresponds to no lost frame. 

\textbf{Packet loss around handovers} is the share of frames lost within $\pm$2~s of each \papername handover, evaluated at the same instants for every receiver. 

\textbf{Audio quality} is quantified with \gls{pesq} and \gls{stoi}, using the \gls{lc3} loss-replay model of our previous work~\cite{BAERT2024130}. The measured loss patterns are replayed on \gls{lc3}-coded speech (16~kHz, 40~B frames, 10~ms) with \gls{plc}, and all receivers are scored on identical speech segments. 

\textbf{Synchronization} is the offset between the broadcasters' first transmissions in the same \gls{big} event, captured with a logic analyzer on the radio transmit pins. 

\textbf{Neighbor measurement success} is the share of snooped control subevents with a valid \gls{crc}. 

\textbf{Energy} is the average receiver current for the radio and controller, without \gls{lc3} decoding, measured with a Power Profiler Kit II at 100~kS/s. 

\textbf{Announcement timeliness} is the share of announcements joined before the first audio frame.

\subsection{Synchronization Accuracy and Offset Tolerance} 

\begin{figure} 
    \centering
    \includegraphics[width=\columnwidth]{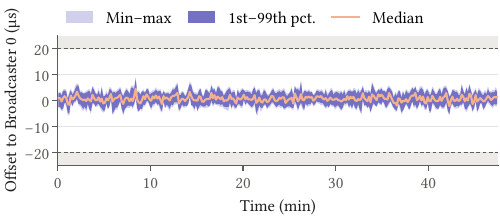}
    \caption{On-air offset of the broadcasters relative to broadcaster~0 over 47~min of audio streaming, per 10~s, the 1st--99th percentile, and the minimum and maximum. The dashed lines mark the sampling window of the control subevent.}
    \Description{Time series over 47 minutes of the transmission offset of three broadcasters relative to the first one. The median stays within a few microseconds of zero, and the minimum and maximum stay between about minus 6 and plus 9 microseconds, well inside dashed lines at plus and minus 20 microseconds.}
    \label{fig:sync}
\end{figure}

To analyze the synchronization feasibility, the on-air timing of the four broadcasters was captured during 47~min of audio streaming, covering 284,868 \gls{big} events. Figure~\ref{fig:sync} shows the offset of each broadcaster relative to the first one. The offsets remain between $-5.8$ and $+9.1$~\textmu s over the entire capture, without any drift. The spread between the earliest and the latest broadcaster in each event has a median of 2.5~\textmu s and a 99th percentile of 5.6~\textmu s. Two shorter captures of 11 and 14~min confirm these values, with a 99th percentile of 5.1--6.1~\textmu s. This error originates from the timestamp noise of the software \gls{ptp} implementation (Appendix~\ref{app:synchronization_error}).

The offset tolerance of the receiver was evaluated by shifting the \gls{big} anchor of one broadcaster by a fixed value. Up to $\pm$20~\textmu s, 84--95\% of the neighbor measurements succeed and 96--100\% of the forced handovers lose no frame, equal to the aligned case. From 40~\textmu s onward, no neighbor measurement succeeds and no handover is triggered, as the control subevent falls outside the sampling window of $\pm$20~\textmu s. The largest measured offset of 9.1~\textmu s therefore leaves a margin of more than a factor of two. 

\subsection{\papername Handover Parameter Selection and Neighbor Sampling} \label{sec:eval:decision}

\begin{figure} 
    \centering
    \includegraphics[width=\columnwidth]{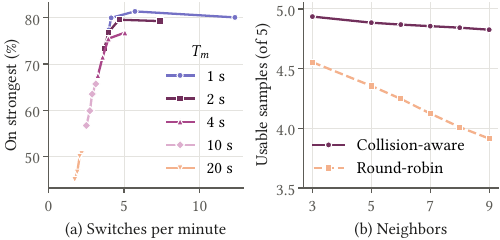}
    \caption{Handover decision and neighbor measurement. (a)~Switches per minute against the time on the strongest broadcaster per measurement period $T_m$, for margins of 9, 6, 3, and 0~dB from left to right. (b)~Usable neighbor samples per measurement window of five control subevents.}
    \Description{Two panels. Left: time on the strongest broadcaster against switches per minute, one line per measurement period from 1 to 20 seconds, with points for margins of 0 to 9 dB. Shorter periods reach about 80 percent; at 20 seconds it drops to about 45 to 50 percent. Right: usable neighbor samples per window against the number of neighbors; the collision-aware schedule stays near 4.9 of 5, round-robin drops from 4.6 to 3.9.}
    \label{fig:decision}
\end{figure}

The handover decision trades responsiveness against stability and depends on three parameters: the margin by which a neighbor must exceed the current broadcaster, the period $T_m$ between measurement windows, in which the receiver records the \gls{rssi} of all broadcasters, and the average of the \gls{rssi} across windows. Five additional walks were recorded with $T_m=1$~s, and the decision was replayed offline. A period of $k$~s is emulated by keeping every $k$-th window, pooling the $k$ possible starting windows. Three metrics are reported: switches per minute, ping-pongs (returns to the previous broadcaster within 30~s), and the share of time on the strongest broadcaster, defined by each broadcaster's median \gls{rssi} within $\pm$5~s.

Figure~\ref{fig:decision}a shows the effect of the margin and the measurement period. Without a margin, at $T_m = 1$~s, the receiver switches 12.3 times per minute, 7.3 of which return to the previous broadcaster within 30~s. A margin of 3~dB halves the switches to 5.7 per minute and the ping-pongs to 2.0, while slightly increasing the time on the strongest broadcaster to 81\%. Larger margins reduce the switching further at the cost of remaining on a weaker broadcaster, reaching 77\% at 9~dB. Longer measurement periods reduce the switches further but delay the reaction to the listener's movement: at 3~dB, the time on the strongest broadcaster drops to 76\% at 4~s, 64\% at 10~s, and 50\% at 20~s. 
Averaging the \gls{rssi} across windows with a weight of 1/2 increases this share to 85\% without a margin, while stronger averaging lags behind the listener (Appendix~\ref{app:averaging}). No single setting performs best on all metrics, as the best choice depends on the transmit power and coverage. Reducing the power shrinks the coverage of each broadcaster, so the receiver must switch more often. At $-8$~dBm, however, the coverage becomes so small that only 35\% of the neighbor measurements return a reading, due to range rather than collisions. The receiver then stays on its broadcaster not by choice but because it rarely hears a neighbor. At low power, the measurement period therefore determines whether the receiver switches in time.

Control subevents of different broadcasters collide when they fall on the same channel (Section~\ref{sec:design-measure}), which happens for 7.9\% of the subevents with four broadcasters and 21.8\% with ten, in agreement with Eq.~\eqref{eq:collision}. A collision leaves no usable reading: none of the measurements on a shared channel returned one, as identified by recomputing the channels of all logged windows.

Figure~\ref{fig:decision}b shows the usable neighbor samples per measurement window, simulated for up to nine neighbors with random access addresses. The collision-aware schedule of \papername obtains 4.8--4.9 of the five samples for every neighbor count, whereas a round-robin schedule drops from 4.6 with three neighbors to 3.9 with nine. With more than five neighbors, a single window cannot measure every neighbor. As a result, the least recently measured neighbor may go 3.6--7.1 windows without being measured. Continuing the round-robin order across windows reduces this gap to 1.8--3.1 windows, but leaves the collisions unaddressed.

\subsection{Handover Performance}
\label{sec:eval:handover}

\begin{figure} 
    \centering
    \includegraphics[width=\columnwidth]{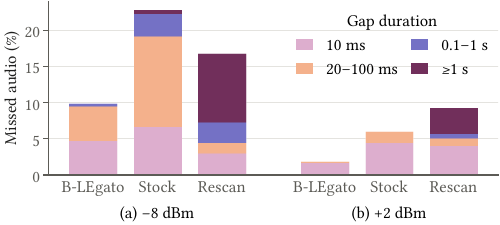}
    \caption{Share of walking time with missed audio at (a) -8~dBm and (b) +2~dBm, split by the duration of the gap in which it was lost.}

    \Description{Two panels of stacked bar charts, for a transmit power of -8 dBm and of +2 dBm. Each panel has three bars, for B-LEgato, Stock, and Rescan, showing the missed audio in seconds per minute of walking on a scale from 0 to 10. Each bar is split by gap duration into four categories: 10 ms, 20 to 100 ms, 0.1 to 1 s, and 1 s or longer. B-LEgato has the lowest bars, made up only of short gaps. Rescan has a large share in gaps of one second or longer. Stock misses audio mainly in many short gaps. All bars are higher at -8 dBm than at +2 dBm.}
    \label{fig:handover}
\end{figure}

We compare \papername against two baselines using the same experimental walking routes. The Standard Auracast "stock" receiver runs the unmodified broadcast sink of the nRF Connect SDK. It remains on its broadcaster until the \gls{big} synchronization times out after 1000~ms, and then scans for a new broadcaster. As standard Auracast defines no handover, the rescan receiver represents the best a receiver can do today without infrastructure support. It extends the stock receiver with a proactive handover: when the averaged \gls{rssi} of its broadcaster drops below $-85$~dBm, it scans the advertising channels and moves to the strongest broadcaster if that one exceeds the current one by 6~dB, at most once every 5~s. Each move repeats the full discovery and synchronization procedure of Section~\ref{subsec:discovery_and_sync}. Ten walks of 3~min were recorded, six at a reduced transmit power of -8~dBm, where no single broadcaster covers the walking loop (Appendix~\ref{app:pilot}), and four at the full power of +2~dBm.

Figure~\ref{fig:handover} shows how the missed audio of the three receivers is distributed over gaps of different durations. \papername performed 74 handovers during these walks. The median interruption equals one isochronous interval of 10~ms, the longest interruption is 30~ms, and 91\% of the handovers lose no frame. Over 109 additional handovers in the walks of Section~\ref{sec:eval:decision}, the longest interruption is 120~ms. \papername misses only 4.0~s of audio per minute, entirely in gaps of at most 210~ms. The stock receiver, in contrast, changed broadcaster only three times, each after an interruption of 1.7~s at the median and up to 2.3~s (Appendix~\ref{app:handover}), as it only leaves a broadcaster once its \gls{big} synchronization times out. It therefore remains on a weakening broadcaster at the coverage boundary and misses 9.5~s of audio per minute, more than twice as much as \papername, mostly in many short gaps rather than in its few changes. The rescan receiver changed broadcaster 79 times, interrupting the audio for 1.0~s at the median and up to 6.7~s (Appendix~\ref{app:handover}), as it leaves the \gls{big}, searches the periodic advertising, and synchronizes to the new broadcaster. It spends 8.8\% of the walking time off the \gls{big} and misses 8.2~s of audio per minute, of which 51\% falls in gaps longer than 1~s.

In terms of audio frame loss, over all walks, \papername delivers 93.4\% of the audio frames, compared to 84.2\% for the stock receiver and 86.3\% for the rescan receiver. At reduced power the difference grows, with 90.0\% compared to 77.2\% and 83.2\%, while at full power it shrinks to 98.0\% compared to 93.8\% and 90.6\%. The stock receiver lost its synchronization only three times, as the 1000~ms timeout keeps it on a weakening broadcaster, and its loss consists of many short gaps at the coverage boundary. Shortening the timeout does not close this gap, as a sweep from 100 to 1000~ms yields 13.8--41.9\% of the frames delivered, compared to 91.0--98.1\% for \papername in the same sweep.

To isolate the effect of handovers, the loss is evaluated within $\pm$2~s of each \papername handover, where the listener crosses from the coverage of one broadcaster into that of the next. In these windows, the stock receiver loses 16.0\% of the frames and the rescan receiver 13.2\%, compared to only 7.2\% for \papername. This loss stems from the weak signal at the coverage boundary rather than the handover itself, decreasing to 2.9\% in the walks at full power.

\subsection{Audio Quality}
\label{sec:eval:audio}
We next evaluate the impact of \papername, standard Auracast (stock receiver), and the rescan baseline on packet loss and audio quality during handovers. The measured loss of each receiver was evaluated on 20 speech recordings, with 20 random snippets per recording and walk, and every receiver was scored on the same snippet. The walks were recorded with \gls{rtn}~1, and four more walks at $-8$~dBm with \gls{rtn}~2. To assess other configurations, the loss at \gls{rtn}~0, 2, and 4 is derived from the measured traces. Per window of one second, \gls{rtn}~0 accepts only the first transmission. Each additional retransmission recovers a lost frame with probability $1-p$, where $p$ is the measured retransmission failure rate in that window. Frames missed while a receiver was not synchronized to the \gls{big} remain lost. On a static bench measurement, this model predicts a loss of 6.9--7.7\% at \gls{rtn}~0 and 0.06--0.09\% at \gls{rtn}~2, compared to the measured 6.9--9.0\% and 0.06--0.20\%. At $-8$~dBm, the \gls{rtn}~2 walks lose 3.7\%, 11.8\%, and 16.0\% of the frames for \papername, the stock receiver, and the rescan receiver, compared to 5.3\%, 15.6\%, and 13.9\% derived from the \gls{rtn}~1 walks at the same power.

\begin{figure}[t]
    \centering
    \includegraphics[width=\columnwidth]{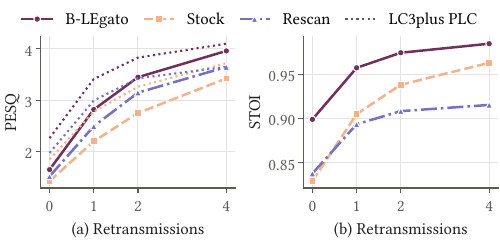}
    \caption{Audio quality of the three receivers over the walks of Section~\ref{sec:eval:handover}, against the number of retransmissions. \gls{rtn}~1 is measured, the other values are derived from the measured traces. (a)~\gls{pesq} with \gls{lc3} (solid) and LC3plus (dotted) \gls{plc}. (b)~\gls{stoi} with \gls{lc3}.}
    \Description{Two panels against retransmissions 0, 1, 2 and 4. Left: PESQ rises for all receivers, with \papername highest, from about 1.6 to 3.9 with LC3 and higher with LC3plus. Right: STOI of \papername rises from 0.90 to 0.98, the stock receiver from 0.81 to 0.95, and the rescan receiver levels off near 0.89.}
    \label{fig:audio}
\end{figure}

Figure~\ref{fig:audio} shows the resulting quality. At \gls{rtn}~1, \papername achieves a \gls{pesq} of 2.82 and a \gls{stoi} of 0.957, compared to 2.20 and 0.905 for the stock receiver and 2.49 and 0.893 for the rescan receiver. Around handovers, the intelligibility of \papername remains at a \gls{stoi} of 0.955, compared to 0.913 and 0.888. The \gls{pesq} of all receivers remains low, as the coded speech is sensitive to even single lost frames. Clips without loss score 4.26, while the 6.8\% of isolated frames lost by \papername already reduce the score by more than one point.

Additional retransmissions resolve this for \papername. At \gls{rtn}~2, its loss decreases to 3.3\%, raising the \gls{pesq} to 3.45 and the \gls{stoi} to 0.974, and at \gls{rtn}~4 to 1.2\% with a \gls{pesq} of 3.96. The measured \gls{rtn}~2 walks confirm this, with a \gls{pesq} of 3.22 and a \gls{stoi} of 0.972 for \papername, compared to 2.38 and 0.933 for the stock receiver and 2.95 and 0.839 for the rescan receiver. The baselines benefit less, as retransmissions cannot recover the audio missed while a receiver is off the \gls{big} or remains on a weakening broadcaster. At \gls{rtn}~4, the stock receiver still loses 5.7\% of the frames and the rescan receiver 7.9\%, limiting the \gls{stoi} of the rescan receiver to 0.915. \Gls{plc} with LC3plus instead of \gls{lc3} improves the \gls{pesq} of all receivers by 0.5–0.6 at the measured \gls{rtn}~1. Combined with \gls{rtn}~2, \papername reaches a \gls{pesq} of 3.83, with 89\% of the clips above 3.

\subsection{Current consumption}\label{sec:eval:energy}

Finally, we evaluate the energy cost of enabling seamless handover by comparing the power consumption of \papername with a stock receiver (standard Auracast) and the rescan baseline. Table~\ref{tab:energy} lists the average current per receiver and mode, relative to a stock receiver on a standard broadcast. These values exclude \gls{lc3} decoding, which costs every receiver the same, so the relative increases are an upper bound. \papername increases the current by 15.0\% at $T_m = 10$~s and by 16.9\% at $T_m = 1$~s. Each measurement window costs only 8.2--8.9~\textmu C, or 9~\textmu A between the two periods, and a handover costs about 1.4~\textmu C, within the measurement noise. Most of the increase instead stems from the control subevent of the \papername broadcast: folding the current trace on the 10~ms \gls{big} interval shows that it keeps the receiver active for about 1~ms longer in every event. A stock receiver on the \papername broadcast therefore draws 570~\textmu A, an increase of 17.2\%, slightly more than the \papername receiver itself. The rescan receiver draws 39.0\% more, as it repeatedly scans for the strongest broadcaster.

While idle on the periodic advertising train, awaiting an announcement, \papername draws 93~\textmu A, 81\% less than the stock receiver following a standard Auracast broadcast. Despite the additional connection to the phone, the assistant-driven mode draws 3.8--5.4\% below the receiver-driven mode, as the phone takes over the neighbor measurements.

\begin{table}[t]
  \centering
  \small
  \caption{Average receiver current for the radio and controller, excluding LC3 decoding, relative to a Stock receiver on a standard Auracast broadcast.}
  \label{tab:energy}
  \begin{tabular}{llrr}
    \toprule
    Receiver & Mode & Current & Increase \\
    \midrule
    Stock & standard broadcast            & 486~\textmu A & -- \\
    Stock & \papername broadcast              & 570~\textmu A & 17.2\% \\
    \papername   & receiver-driven, $T_m = 10$~s & 559~\textmu A & 15.0\% \\
    \papername   & receiver-driven, $T_m = 1$~s  & 569~\textmu A & 16.9\% \\
    \papername   & assistant-driven              & 538~\textmu A & 10.6\% \\
    \papername   & idle on periodic advertising  & 93~\textmu A  & $-80.8$\% \\
    Rescan   & \papername broadcast              & 676~\textmu A & 39.0\% \\
    \bottomrule
  \end{tabular}
\end{table}

\subsection{Features and Robustness}
\label{sec:eval:features}
Beyond seamless handover, \papername claims that listeners can play personal audio and still receive every announcement from its start, and that the system remains usable when a broadcaster fails or a receiver does not implement \papername. We validate these claims in dedicated experiments, separate from the walks of Section~\ref{sec:eval:handover}.

\textbf{Announcements.} A receiver idle on the periodic advertising joins the broadcast when the countdown of an announcement starts. Of the 98 announcements with a lead of at least 250~ms, 97 were joined before their first frame (Appendix~\ref{app:announcements}). Shorter leads leave too little time to synchronize, with 92\% of the announcements joined in time at 120~ms and 61\% at 60~ms. A receiver that ignores the countdown and only reacts to active audio joins 95\% of the announcements late, missing 3.6 frames at the start on average.

\textbf{Personal audio.} While idle on the periodic advertising, the receiver plays personal audio received over a \gls{cis}, streamed by an nRF54L15 DK that emulates the phone. The receiver delivered 99.8--100\% of the personal audio frames and resumed the audio 236--296~ms after returning from the broadcast. Visits for neighbor measurements caused most interruptions, accounting for 218 of 224~s in the longest run.

\textbf{Broadcaster failure.} When the serving broadcaster was switched off, the \papername receiver identified the loss after its criterion of 500 or 1000~ms. The receiver synchronized to the remaining broadcaster after a median of 250~ms (180--420~ms), resuming the audio after about 0.75 and 1.25~s in all ten failures per criterion. The stock receiver resumed only after a median of 1.4~s and did not resume at all in one of ten cases.

\textbf{Configuration.} On a static bench, retransmissions reduce the loss from 7--9\% without retransmission to 0.3--0.7\% with one, 0.06--0.2\% with two, and 0.01\% with four. In 8 of 42 runs, configurations with long \gls{big} events, such as 160~B frames or multiple \glspl{bis}, lost exactly one in six events, as the receiver skipped the event that coincides with the periodic advertising every 60~ms.

\textbf{Standard receivers.} A commercial Auracast receiver, the MoerLab MoerDuo Plus\footnote{\url{https://www.moor-audio.com/products/moerduoplus-auracast-audio-receiver}}, played the \papername broadcast without modification. A test signal was broadcast, and damaged frames were detected by their low correlation with the reference. With a single broadcaster, 1.0\% of the frames were damaged (\gls{pesq} 3.16, \gls{stoi} 0.969) and with all four broadcasters active, 2.4\% (\gls{pesq} 2.98), with no dropout longer than 30~ms. As removing the synchronization between the broadcasters did not reduce this loss (2.5\%), it stems from interference rather than synchronization. For the stock receiver at a fixed position, synchronization increased the loss from 1.3\% to 2.0\%.

\section{Implications and Limitations} \label{sec:discussion}
The results demonstrate the practical feasibility of \papername. Next, this section highlights several limitations and deployment considerations that warrant further discussion.

\textbf{Cost of the control subevent.} To support weak broadcasters and coverage edges, the control \gls{pdu} should be broadcast continuously. While the measurements are cheap, the control subevent keeps every receiver, including standard ones, active for about 1~ms longer per event (Section~\ref{sec:eval:energy}). Receivers could instead listen only when needed, e.g. when their \gls{rssi} drops below a threshold. Likewise, measuring neighbors on their periodic advertising instead of visiting the broadcast would avoid most interruptions of personal audio, at a lower measurement rate.

\textbf{Adaptive handover decision.} No fixed margin suits every situation. Without a margin, 59\% of the switches return to the previous broadcaster within 30~s, while a margin of 9~dB keeps the receiver longer on a weaker broadcaster. Averaging across windows already outperforms a fixed margin of 3~dB, raising the time on the strongest broadcaster from 81\% to 85\%. As the measurement quality also differs per neighbor, a margin adapted to the number and age of each neighbor's readings, and to movement, could switch earlier when the evidence is strong and later when it is sparse.

\textbf{Scaling to dense deployments.} \papername avoids predicted collisions when scheduling its own neighbor measurements, but cannot prevent collisions between independently operating receivers and broadcasters. Consequently, broadcaster synchronization increased the packet loss observed by a stock Auracast receiver by 0.7\%. Neighbor-aware hopping could place the broadcasters on disjoint channels. Alternatively, the broadcasters could offset their control subevents by more than the on-air time $T_{ctrl}$, similar to the random advertising delay. Announcing these offsets in the neighbor list keeps the receive window short, whereas random offsets require a wider one. Finally, symbol-level synchronization, which would let the broadcasters transmit as one coherent source, would require hardware timestamping or a shared clock (Appendix~\ref{app:synchronization_error}).

\textbf{Encryption and neighbor configuration.} \papername leaves broadcast encryption unchanged: the central configures all broadcasters with the same encryption parameters, and receivers obtain the Broadcast Code out of band, as for a single broadcaster. In our deployment, each broadcaster's neighbor list contains all other broadcasters. Selecting neighbors automatically, e.g. from the overlap observed by receivers, and evaluating encrypted broadcasts are left to future work.

\textbf{Limitations.} Retransmission counts other than those measured are derived from measured traces, audio quality is estimated with objective metrics instead of a listening test, and energy was measured at a static position without \gls{lc3} decoding. Personal audio was evaluated with an emulated phone, compatibility with a single commercial receiver. All custom receivers are nRF54L15 devices, so the timing margins may differ for other radios.

\section{Related Work}  \label{sec:related}

\textbf{LE Audio and Auracast.} Academic work on broadcast audio remains limited, covering the audio quality of a single broadcast stream under packet loss~\cite{BAERT2024130} and the security of \glspl{bis}~\cite{3639940.3639973}. The authors in~\cite{10193566} derive requirements for assistive listening with Auracast in large venues, observing that automatic connectivity remains unsolved. Closest to our work, MANTIS~\cite{mantis} passes the broadcaster role of an ongoing \gls{bis} between devices without disturbing its timing, whereas \papername moves the receiver between simultaneously active broadcasters. Repeater nodes extend the coverage of a broadcast, but leave the receivers of the repeater and of the original broadcaster unsynchronized~\cite{bhat2023}. The Bluetooth \gls{sig} recommends a common broadcast name for transmitters carrying the same content, without defining a handover~\cite{sigguide}. Commercially, Auri lets receivers roam between multiple transmitters~\cite{auri}, but the underlying mechanism is not disclosed.

The inventors in~\cite{zgmicro} synchronize secondary transmitters to a primary transmitter over the air, where all transmit the same audio in \glspl{big} that differ only in their \gls{saa}. A receiver uses its idle time to receive the other \glspl{big} and judge their link quality by \gls{rssi} or packet error rate, and then selects a \gls{big} without a new synchronization. However, the patent leaves open when these measurements fit around the receiver's own reception, and selects the best \gls{big} only according to established rules, without a switching trigger. It also relies on a single \gls{pa} train from the primary transmitter and reports no implementation or measurements. \papername addresses exactly these points with a collision-aware measurement schedule, announcement signaling, explicit switching rules, and an implementation validated on hardware. Other prior works transmit a signal between transmitters within one coverage area~\cite{sonova}, schedule multiple audio sources~\cite{televic}, or reserve the control subevent for vendor-specific use~\cite{qualcomm}. However, none measures neighboring broadcasters in the control subevent or reports a deployment.

\textbf{Multi-transmitter broadcast.} Broadcast radio provides wide-area coverage to receivers without an uplink. \gls{dab} offers service following, where the network signals the alternative frequencies and ensembles carrying the same service, allowing a receiver to retune when its signal degrades~\cite{dab}. In DVB-H, a receiver measures the neighboring cells in the idle periods between bursts~\cite{yang2004}. \papername applies this pattern in its neighbor lists and control subevents, but a \gls{bis} hops on every subevent, so a switch additionally requires aligned event timing and counters. Concurrent transmissions avoid handover altogether, as all transmitters send the same signal~\cite{10.1145/3462755}, yet with the timing requirements discussed in Section~\ref{sec:switching}.

\textbf{Announcement signaling.} Receivers commonly save resources by ignoring a data channel until the infrastructure signals pending traffic, as in cellular paging and wake-up signals~\cite{hoglund2024}. The closest equivalent for audio is the announcement switching of DAB, which lets a receiver interrupt its current audio for a signaled announcement, such as a traffic message~\cite{dab}. However, to the best of our knowledge, no prior work implements and evaluates handover between Auracast broadcasters, or announces audio to receivers before it starts.

\section{Conclusion}  \label{sec:conclusion}
This paper presented \papername, a wide-area Auracast system in which time-synchronized broadcasters transmit the same audio and a receiver switches between them without resynchronizing. A receiver measures its neighbors in simultaneous control subevents without losing audio, and a countdown in the periodic advertising allows it to play personal audio and still join each announcement before its first frame. This work demonstrates that receiver-driven handover in Auracast is feasible on commodity hardware, reducing the switching interruption from about one second to a single isochronous interval and halving the packet loss around handovers compared to the stock receiver (standard Auracast). Our results also show that the cost of the system lies mainly in the control subevent, which affects every receiver of the broadcast, and not in the neighbor measurements themselves, while stock receivers continue to play the broadcast unmodified.

Future work could integrate Bluetooth Channel Sounding into the broadcasters, so that a receiver selects the closest broadcaster from a measured distance instead of an \gls{rssi} that fluctuates with body shadowing and multipath. The handover decision, collision avoidance, and the cost of the control subevent discussed in Section~\ref{sec:discussion} offer further improvements. Finally, a listening study, encrypted broadcasts, and automatic neighbor selection would bring \papername closer to deployment in public venues.

\begin{acks}
This research was funded by the imec ICON project UBIWAU, financed by imec and Flanders Innovation \& Entrepreneurship. Anthropic’s Claude (Opus, Sonnet, and Haiku 5.5) was used to assist with development and data-analysis and plotting scripts. All designs, experiments, and results are the authors' own, and the authors checked all text, code, and numbers.
\end{acks}

\bibliographystyle{ACM-Reference-Format}
\bibliography{references}

\appendix
\section{BIGInfo Fields}\label{app:biginfo} 

\begin{figure}
    \centering
    \includegraphics[width=\columnwidth]{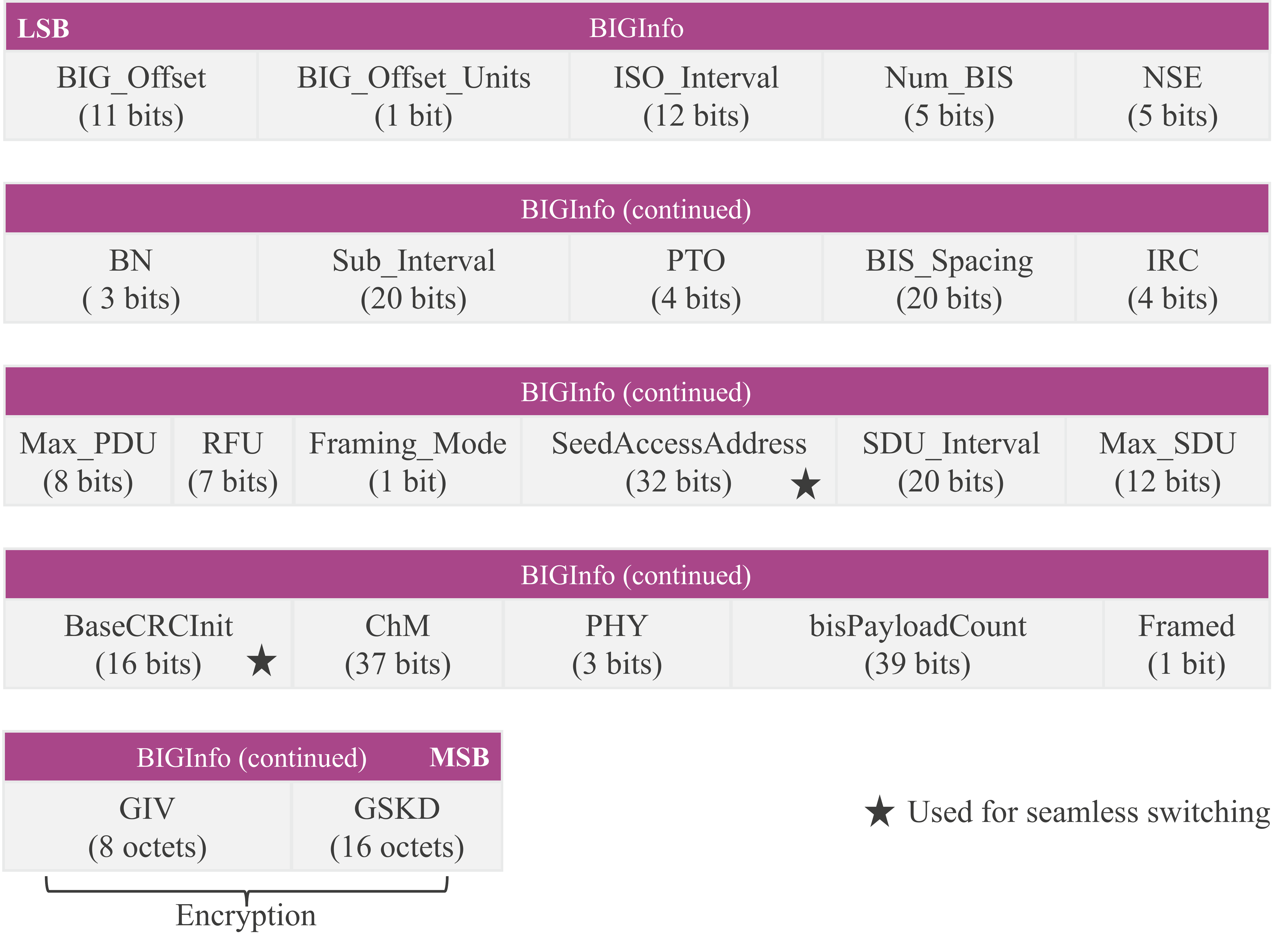}
    \caption{\texttt{BIGInfo} field layout and sizes. The starred \gls{saa} and BaseCRCInit are used for seamless switching by \papername. \gls{giv} and \gls{gskd} are encryption fields.}
    \Description{BIGInfo fields are shown from least significant bit to most significant bit, with each field's size. The fields are BIG_Offset (11 bits), BIG_Offset_Units (1 bit), ISO_Interval (12 bits), Num_BIS (5 bits), NSE (5 bits), BN (3 bits), Sub_Interval (20 bits), PTO (4 bits), BIS_Spacing (20 bits), IRC (4 bits), Max_PDU (8 bits), RFU (7 bits), Framing_Mode (1 bit), SeedAccessAddress (32 bits), SDU_Interval (20 bits), Max_SDU (12 bits), BaseCRCInit (16 bits), ChM (37 bits), PHY (3 bits), bisPayloadCount (39 bits), and Framed (1 bit). SeedAccessAddress and BaseCRCInit are marked as used for seamless switching by \papername. The encryption fields are GIV (8 octets) and GSKD (16 octets).}
    \label{fig:biginfo}
\end{figure}

Figure~\ref{fig:biginfo} shows the fields of the \texttt{BIGInfo} that a receiver obtains from the \gls{pa} train before synchronizing to a \gls{big}. \papername uses the \gls{saa} and \texttt{BaseCRCInit} to switch between broadcasters, as all other fields are identical across broadcasters.

\section{Implementation Details}\label{app:params}

\begin{figure}
    \centering
    \includegraphics[width=\columnwidth]{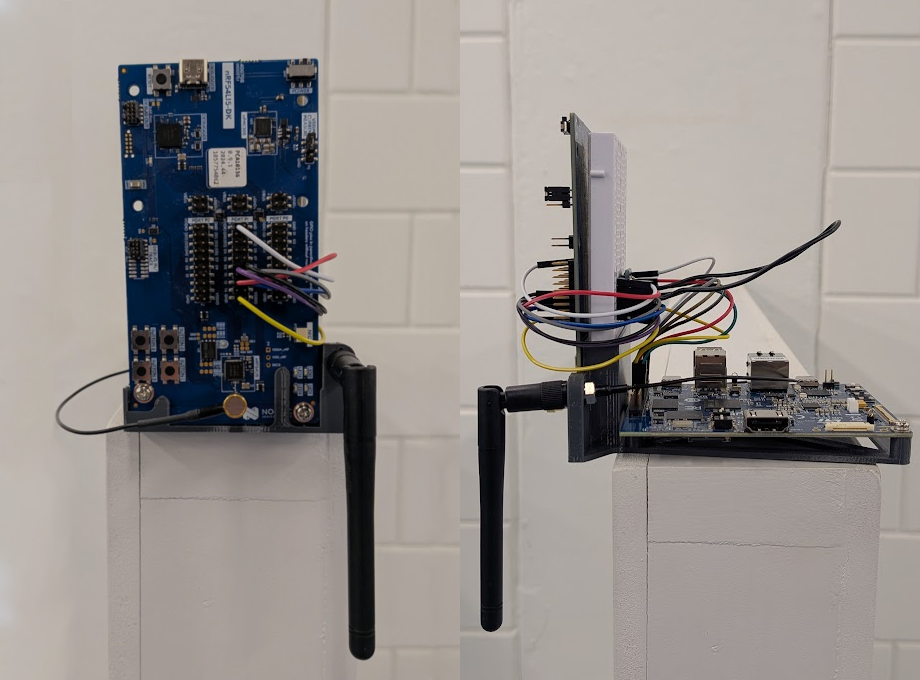}
    \caption{\papername broadcaster: an STM32MP257F-DK for the network and time synchronization, connected over SPI to an nRF54L15 DK with an external dipole antenna for Bluetooth.}
    \Description{Two views of the \papername broadcaster setup, showing the STM32MP257F-DK and nRF54L15 DK connected to an external antenna.}
    \label{fig:broadcaster}
\end{figure}

Figure \ref{fig:broadcaster} shows a \papername broadcaster. The STM32MP257F-DK runs OpenSTLinux 5.0.8 and connects over Ethernet to the central, a Qotom Q800GE mini PC running Ubuntu 22.04. It also connects over SPI to an nRF54L15 DK with an external Siretta Delta 7A dipole antenna. All nRF54L15 firmware, for the broadcasters and the receivers, builds on nRF Connect SDK 3.1.1 with the Zephyr Bluetooth controller. The software on the central and the STM32 is written in Python, and the assistant is a Kotlin application. Table \ref{tab:params-full} lists all parameters of the implementation.

\begin{table}
    \centering
    \caption{Complete parameters of the \papername implementation.}
    \label{tab:params-full}
    \footnotesize
    \setlength{\tabcolsep}{3pt}
    \begin{tabularx}{\columnwidth}{@{}Xl@{}}
        \toprule
        Parameter & Value \\
        \midrule
        \multicolumn{2}{@{}l}{\textit{Time synchronization}} \\
        SPI clock | frame size & 1~MHz | 16~octets \\
        SPI synchronization period | phase & 200 | 2.5~ms \\
        Audio synchronization spacing & $\geq$150~ms \\
        Clock fit window & 128 samples (25.6~s) \\
        Outlier rejection | step detection & 1~ms | 5 samples \\
        Mean-shift inlier window & $\pm$100~\textmu s \\
        Grid lock gain | clamp & 1/8 | $\pm$8~\textmu s \\
        \midrule
        \multicolumn{2}{@{}l}{\textit{Broadcaster}} \\
        $T_\mathrm{ISO}$ | \gls{pa} interval | \gls{pa} offset & 10 | 60 | 5~ms \\
        Start delay | $T_\mathrm{setup}$ & 1 | 1.5~s \\
        $T_m$ | update lead & 10~s | $\geq$500~ms \\
        Instant & first + 7 events \\
        Audio frame lead | maximum lateness & 50 | 2~ms \\
        Announcement lead $T_\mathrm{lead}$ | idle timeout & 500 | 200~ms \\
        Maximum \glspl{bis} | broadcasters & 4 | 4 \\
        \midrule
        \multicolumn{2}{@{}l}{\textit{Receiver}} \\
        Sampling window & $\pm$20~\textmu s \\
        \gls{rssi} averaging weight | Handover margin & 1/4 | 3~dB \\
        Window widening (\gls{big} | \gls{pa}) & 50 | 300~\textmu s \\
        \gls{pa}-to-\gls{big} threshold & $-70$~dBm (4 packets) \\
        \gls{big}-to-\gls{pa} fallback & 3 empty \glspl{pdu} \\
        \texttt{BIG\_Sync\_Timeout} & 1~s \\
        \midrule
        \multicolumn{2}{@{}l}{\textit{Assistant}} \\
        Connection interval | status period & 100 | 500~ms \\
        \gls{rssi} averaging (assistant | receiver) & 1/4 | 1/8 \\
        Handover margin & 3~dB \\
        Reduced margin (receiver $\leq -80$~dBm) & 1~dB \\
        Switch condition & 2 wins, $\geq$2~s apart \\
        Maximum sample age & 3~s \\
        \bottomrule
    \end{tabularx}
\end{table}

\section{Synchronization Error Between Broadcasters}
\label{app:synchronization_error}

\begin{figure}
    \centering
    \includegraphics[width=1\linewidth]{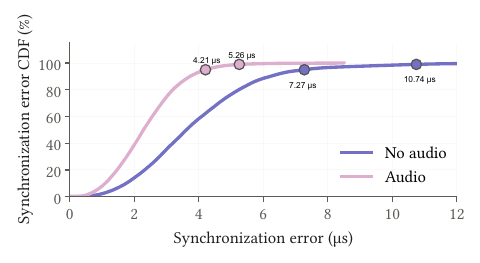}
    \caption{Spread of the on-air transmission time over the four broadcasters per \gls{big} event, with and without audio. With audio, the audio packets serve as additional timing samples, lowering the 99th percentile from 10.7 to 5.3~\textmu s.}
    \Description{Cumulative distributions of the spread between the earliest and latest broadcaster per event. Without audio, the median is 3.6 microseconds and the 99th percentile 10.7; with audio, the median is 2.3 and the 99th percentile 5.3 microseconds.}
    \label{fig:sync-audio}
    
\end{figure}

The broadcasters themselves place their \gls{big} anchors within a standard deviation of 0.35~\textmu s of the shared time base, so the remaining error originates from the timestamp noise of the software \gls{ptp} implementation. Each broadcaster estimates its clock offset and drift with a least-squares
line fit over a sliding window of $N = 128$ \gls{ptp} timestamps and uses the fit at its newest sample, where white timestamp noise $\sigma$ gives an error of $2\sigma/\sqrt{N}$. The timestamp noise of 6.4--7.1~\textmu s predicts an offset of 1.1--1.3~\textmu s per broadcaster, matching the measured 0.9--1.0~\textmu s. The synchronization is therefore limited by the timestamping and not by the controller or the radio. Figure~\ref{fig:sync-audio} compares captures without audio, covering 183,057 \gls{big} events, and with audio, covering 195,245 events. During audio transmission, the audio frame headers serve as additional timing samples, lowering the median spread from 3.6 to 2.3~\textmu s, the 95th percentile from 7.3 to 4.2~\textmu s, and the 99th percentile from 10.7 to 5.3~\textmu s.

\section{Selection of the Reduced Transmit Power}
\label{app:pilot}

The reduced transmit power of Section~\ref{sec:eval:handover} was selected in a pilot, where each broadcaster was active alone and the receiver was carried once along the walking loop without switching. The selection criterion was a delivery below 80\% for every broadcaster, so that no broadcaster covers the loop alone and every walk requires handovers. Table~\ref{tab:pilot} lists the share of delivered frames per broadcaster and transmit power. At $-4$~dBm, broadcaster~4 still delivers 84.0\% of the frames. At $-8$~dBm, all four broadcasters remain below 80\%, with 58.6--76.6\%, making it the highest transmit power that meets the criterion.

\begin{table}
  \centering
  \caption{Share of frames delivered over the walking loop with a single broadcaster active, per transmit power.}
  \label{tab:pilot}
  \begin{tabular}{lrrrr}
    \toprule
    Broadcaster & $-16$~dBm & $-12$~dBm & $-8$~dBm & $-4$~dBm \\
    \midrule
    1 & 48.6\% & 54.6\% & 65.5\% & 77.9\% \\
    2 & 25.0\% & 43.2\% & 58.6\% & 73.7\% \\
    3 & 39.4\% & 50.6\% & 61.9\% & 78.5\% \\
    4 & 38.2\% & 69.5\% & 76.6\% & 84.0\% \\
    \bottomrule
  \end{tabular}
\end{table}

\section{Interruption per Broadcaster Change}
\label{app:handover}

\begin{figure}
  \centering
    \includegraphics[width=\columnwidth]{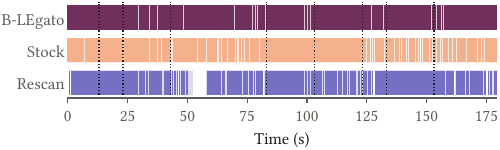}\\
  \small (a) +2~dBm
  \includegraphics[width=\columnwidth]{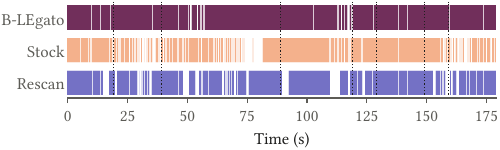}\\
  \small (b) -8~dBm\\[2pt]
  \caption{Frames received by the three receivers during one walk at (a) +2~dBm and (b) -8~dBm.}
  \Description{Two timeline plots, for a single walk at +2 dBm and at -8 dBm, each spanning about 180 seconds. Each plot has three rows, for B-LEgato, Stock, and Rescan, marking the received audio frames over time, with gaps where frames were lost. The B-LEgato row is nearly continuous, with only short gaps. The Rescan row shows several gaps of one second or more at its broadcaster changes. The Stock row shows frequent short gaps where the walker crosses the edge of a broadcaster's coverage. The gaps are more frequent and longer at -8 dBm.}
  \label{fig:timeline}
\end{figure}

Table~\ref{tab:handover_changes} lists the interruption at each change of broadcaster during the walks of Section~\ref{sec:eval:handover}, measured from the last frame received from the old broadcaster to the first frame received from the new one. \papername changes broadcaster without leaving the \gls{big}, so 91\% of its 74 handovers lose no frame and the longest interruption is 30~ms. The rescan receiver leaves the \gls{big} at each of its 79 changes, searches the periodic advertising, and synchronizes again, interrupting the audio for 1.0~s at the median and up to 6.7~s. The stock receiver changed broadcaster only three times, after an interruption of 1.7~s at the median, as it remains on its broadcaster until the synchronization times out. Figure~\ref{fig:timeline} shows the received frames of the three receivers during one walk at each transmit power.

\begin{table}
  \centering
  \small
  \setlength{\tabcolsep}{4pt}
  \caption{Interruption at each change of broadcaster over the ten walks of Section~\ref{sec:eval:handover}. An interruption of 0.01~s equals one isochronous interval and corresponds to no lost frame.}
  \label{tab:handover_changes}
  \begin{tabular}{lrrrrr}
    \toprule
    Receiver & Changes & Median (s) & P90 (s) & Max (s) & Lossless \\
    \midrule
    \papername & 74 & 0.01 & 0.01 & 0.03 & 91\% \\
    Rescan   & 79 & 1.00 & 3.44 & 6.73 & 0\% \\
    Stock    & 3  & 1.73 & 2.15 & 2.26 & 0\% \\
    \bottomrule
  \end{tabular}
\end{table}

\section{Averaging Across Measurement Windows}
\label{app:averaging}
\begin{figure}
  \centering
  \includegraphics[width=\columnwidth]{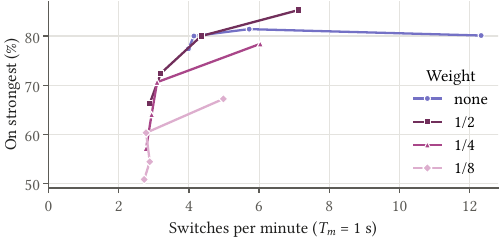}
  \caption{Switches per minute against the time on the strongest broadcaster at $T_m = 1$~s, per averaging weight across windows, for margins of 9, 6, 3, and 0~dB from left to right.}
  \Description{Time on the strongest broadcaster against switches per minute at a 1 second measurement period, one line per averaging weight. A weight of one half reaches the highest share, about 85 percent at 7 switches per minute; weights of one quarter and one eighth stay lower, down to about 50 to 67 percent.}
  \label{fig:averaging}
\end{figure}

\papername decides on the \gls{rssi} of a single measurement window. Figure~\ref{fig:averaging} shows the effect of averaging this value across windows with an exponential weight, replayed at $T_m = 1$~s over the walks of Section~\ref{sec:eval:decision}. A weight of 1/2 suppresses switches caused by single noisy readings. Without a margin, it reduces the switches from 12.3 to 7.1 per minute and the returns within 30~s from 7.3 to 3.8, while increasing the time on the strongest broadcaster from 80\% to 85\%. Stronger averaging lags behind the listener, lowering the time on the strongest broadcaster at a margin of 3~dB to 71\% with a weight of 1/4 and 60\% with 1/8.

\section{Announcement Lead Time}
\label{app:announcements}

Each series consisted of 25--50 announcements of 3~s with random gaps of 4--8~s, announced with a fixed lead time. A join counts as timely when the receiver is synchronized to the \gls{big} before the first frame. Announcements during which the receiver was already on the \gls{big} for neighbor measurements are not counted, which leaves fewer joins while walking. Series at a static position with weak signal are omitted, as the \gls{rssi} trigger keeps the receiver on the \gls{big} there nearly all the time.

\begin{table}
  \centering
  \small
  \caption{Announcements joined before their first frame and mean frames missed at the start, per lead time. The baseline ignores the countdown.}
  \label{tab:announcements}
  \begin{tabular}{lrrrrrr}
    \toprule
    & \multicolumn{3}{c}{Static} & \multicolumn{3}{c}{Walking} \\
    \cmidrule(lr){2-4}\cmidrule(lr){5-7}
    Lead & Joins & In time & Missed & Joins & In time & Missed \\
    \midrule
    60~ms   & 41 & 61\%  & 2.9 & 9  & 89\%  & 0.2 \\
    120~ms  & 25 & 92\%  & 1.7 & 6  & 100\% & 0.0 \\
    250~ms  & 25 & 100\% & 0.0 & 11 & 100\% & 0.0 \\
    500~ms  & 25 & 100\% & 0.0 & 8  & 88\%  & 0.9 \\
    1000~ms & 24 & 100\% & 0.0 & 5  & 100\% & 0.0 \\
    \midrule
    Baseline & 22 & 5\%  & 3.6 & 8  & 50\%  & 1.4 \\
    \bottomrule
  \end{tabular}
\end{table}

\end{document}